# PolicyPFN, a Pretrained Transformer for Estimating Policy Effects from Panel Data

Atta ul Mustafa

College of Islamic Studies, Hamad Bin Khalifa University, Doha, Qatar

atul88769@hbku.edu.qa; attaulmustafa47@gmail.com

**Abstract**

Estimates of policy effects often depend on the method used. This paper introduces PolicyPFN, a transformer pretrained on approximately 43 million simulated panels that estimates the effect of a policy in a new panel without further training. The model predicts the outcomes that treated units would have experienced in the absence of the policy and reports the estimated effect with a 90 percent interval. Its accuracy is evaluated by assigning placebo policies, whose true effect is zero, to 23 public panels on employment, crime, health, public finance and other topics. On twelve panels that were not used during development, PolicyPFN reduces the root mean squared error by 41 percent relative to difference in differences and by 14 percent relative to synthetic difference in differences. Across all 23 panels, it reduces the error by 13 percent relative to an event study. All three reductions are statistically significant. On the twelve panels, the intervals of PolicyPFN contain the true effect in 88 percent of cases, compared with 83 percent for the event study, 81 percent for synthetic difference in differences and 70 percent for difference in differences. The gains in accuracy also hold in larger panels and when units adopt a policy at different dates. The results show that a model trained on simulated data can improve the evaluation of policies in real data.

## 1. Introduction

Much of the evidence on the effects of laws, taxes and training programmes comes from comparing units that were exposed to a policy with units that were not, before and after its introduction. The use of such designs has expanded well beyond applied microeconomics. Goldsmith-Pinkham (2026) documents that by 2024 close to two thirds of papers in applied microeconomics, nearly half of those in finance and more than a third of those in macroeconomics referred to experimental or quasi experimental methods, and that difference in differences accounted for most of the growth outside applied microeconomics. Because a large share of policy conclusions now rests on one family of estimators, the accuracy of these estimators has direct consequences for policy decisions.

Existing evidence raises concerns about this accuracy. Bertrand, Duflo and Mullainathan (2004) assign placebo laws to American states and find that conventional inference reports an effect that is statistically significant at the 5 percent level in up to 45 percent of cases. Subsequent estimators address specific weaknesses of difference in differences, yet the choice among them remains unresolved. Coglianese and Fang (2026) evaluate thirteen estimators in more than 134,000 placebo event studies on American states and conclude that no single method dominates. Preliminary testing does not resolve the choice either, because Roth (2022) shows that conditioning the analysis on a test for differences in earlier trends can distort both estimation and inference. Applied researchers therefore often select an estimator on grounds that their data cannot verify, and different choices can lead to different conclusions about the same policy.

This paper proposes an alternative approach. Rather than imposing a fixed rule for the counterfactual outcome, it trains a transformer on millions of simulated panels in which the counterfactual is known, so that the model learns how to weight the information contained in a panel. The approach builds on prior data fitted networks, which are trained on simulated data sets and then generate predictions for new data without further training (Müller et al., 2022). TabPFN demonstrated the practical value of this approach for small tabular data sets, where it outperformed methods tuned separately for each data set (Hollmann et al., 2025). Related models estimate treatment effects in cross sectional data (Balazadeh et al., 2025; Robertson et al., 2025) and complete matrices with missing entries, including panels with treated units (Saha et al., 2026). These models are not designed specifically for the conditions that are common in policy evaluation, in which panels are short, adoption is related to past outcomes, and the quantity of interest is an average effect with a measure of its uncertainty.

The paper makes three contributions. First, it introduces PolicyPFN, a pretrained model that produces an estimated effect and an interval from a panel and the date of a policy in a single forward pass. Second, it provides an evaluation based on real rather than simulated outcomes. Placebo policies are assigned to 23 public panels that cover employment, crime, health, public finance and other areas, under assignment rules that reflect the ways in which actual policies are adopted, and twelve of these panels were reserved for evaluation after the model had been finalised. Third, the model, the training code and the evaluation code are publicly available, which allows researchers to apply the model to new panels and to evaluate alternative estimators under identical conditions. The remainder of the paper reviews the related literature, describes the model and the evaluation design, presents the results and concludes.

## 2. Related literature

The central difficulty of policy evaluation is that the untreated outcome of a treated unit is not observed. Ashenfelter (1978) showed that the earnings of trainees declined shortly before they entered a training programme, so that a simple comparison of earnings before and after training confounds recovery with the effect of the programme. Difference in differences removes permanent differences between units and common shocks, but it requires parallel trends, and Bertrand, Duflo and Mullainathan (2004) show that serial correlation leads conventional standard errors to be severely understated. Abadie and Gardeazabal (2003) and Abadie, Diamond and Hainmueller (2010) replace the simple average of untreated units with a weighted average that reproduces the path of the treated unit before the policy. Athey et al. (2021) treat the counterfactual outcome as a missing entry in a matrix with a low rank structure, and Arkhangelsky et al. (2021) combine these approaches by weighting both units and periods. Each estimator therefore relies on a different assumption about the evolution of untreated outcomes.

A second strand of the literature concerns treatment timing and the credibility of identifying assumptions. When units adopt a policy at different dates, the conventional regression with unit and year effects uses previously treated units as a comparison group for later adopters, which can bias the estimate and even reverse its sign (de Chaisemartin and D’Haultfœuille, 2020; Goodman-Bacon, 2021). Sun and Abraham (2021) and Callaway and Sant’Anna (2021) therefore restrict the comparison to units that are not yet treated or never treated, and Roth et al. (2023) synthesise these developments. Rambachan and Roth (2023) examine how large a violation of parallel trends would be required to overturn a conclusion. These contributions do not determine which model of the counterfactual is most accurate in a given application. Coglianese and Fang (2026) show that this question is empirically important, since normalising to the last period before the event reduces the error in every setting that they examine, whereas the ranking of estimators varies across outcomes.

Pretrained models make it possible to learn the counterfactual from simulated data. Müller et al. (2022) show that a transformer trained on data sets drawn from a prior distribution approximates the corresponding Bayesian posterior prediction. Hollmann et al. (2025) extend this approach to tabular data, and deHaan and Huang (2026) report that a model of this class predicts changes in corporate earnings more accurately than tree based methods and a fine tuned language model. Balazadeh et al. (2025) and Robertson et al. (2025) develop related models for causal effects in cross sectional data, and Chen et al. (2026) consider treatments that change over time. Because these models require no estimation on the data set of interest, they are well suited to policy evaluation, where a single panel rarely contains enough information to train a flexible model.

Panel data nevertheless require a dedicated design, since Liu et al. (2026) show that repeated measurements can reduce the accuracy of tabular models that treat each row as independent evidence. The study most closely related to this paper is Saha et al. (2026), who introduce MatrixFormer, a pretrained model for matrix completion. MatrixFormer achieves a lower average error than synthetic difference in differences on three placebo benchmarks, although its advantage depends on the design. It is trained on general patterns of missing entries rather than on policy adoption, it is evaluated on panels with 11 to 89 periods before the policy, and the construction of intervals for treatment effects is left to future work. It therefore remains an open question whether a model trained exclusively on simulated panels can improve on methods such as difference in differences, the event study and synthetic control in short panels, particularly when adoption is related to past outcomes. This paper addresses that question.

## 3. The model

### 3.1 The estimation problem

Consider $N$ units observed for $T$ years. A policy starts after year $a$ for the $N_D$ units in group $D$, and $b = T - a$ years follow. The $N_C$ units in group $C$ remain untreated throughout. Let $Y_{i,t}$ be the outcome of unit $i$ in year $t$. The model starts from the residuals of a difference in differences comparison, which remove the average of each unit before the policy and the average change of the untreated units in each year,

$$R_{i,t} = Y_{i,t} - \bar{Y}_i - \frac{1}{N_C} \sum_{j \in C} \left( Y_{j,t} - \bar{Y}_j \right) \tag{1}$$

where a bar denotes the average of a unit over the $a$ years before the policy. The difference in differences estimate is the average residual of the treated units after the policy,

$$\tau_{\text{DiD}} = \frac{1}{N_D b} \sum_{i \in D} \sum_{t > a} R_{i,t} \, . \tag{2}$$

This estimate equals the true average effect on the treated plus an error, denoted $\delta$, which is the value that the same average would have taken in the absence of the policy. Difference in differences sets $\delta$ to zero. An event study normalised to the last year before the policy sets it equal to the average residual of the treated units in that year. Synthetic control methods infer it from weighted averages of untreated units. PolicyPFN predicts $\delta$ from the data, and the estimated effect is

$$\hat{\tau} = \tau_{\mathrm{DiD}} - \hat{\delta}. \tag{3}$$

The outcomes of treated units after the policy are not provided to the model and enter only through the first term of equation (3). This design has two implications. First, the model cannot shrink an estimated effect toward zero on the basis of prior information about typical effect sizes, because it does not observe the outcomes that contain the effect. Second, the estimation error does not depend on the magnitude, sign or shape of the true effect, so that an evaluation in which the true effect is zero is also informative about accuracy when the effect is not zero. The usual identifying conditions continue to apply. Units must not anticipate the policy, the policy must not affect untreated units, and the untreated units must be informative about the counterfactual outcomes of the treated units.

## 3.2 Simulated panels

The model is trained exclusively on simulated panels, so the simulation design determines the range of processes that it can represent. A new panel is generated for every training example. The outcome of a unit is the sum of a unit specific level, up to three common shocks with heterogeneous loadings, a unit specific linear trend that is present in some of the panels, and an error term. The common shocks are either highly persistent or follow an autoregressive process with a randomly drawn coefficient. The errors follow a first order autoregressive process whose persistence is close to one in approximately 60 percent of the panels and is drawn from the full unit interval in the remainder. Some panels also include heteroskedasticity across units or convergence, under which units with a high initial level grow more slowly. Table A1 in the appendix reports the settings. The simulation is not intended to reproduce a specific economy. Its purpose is to cover a wide range of processes, so that the model must infer the relevant one from the observed panel.

The assignment of policies in the simulations reflects the forms of selection that complicate policy evaluation. Treatment is random in approximately one third of the panels. In the remainder, the probability of treatment depends, with random strength and sign, on the level of the outcome, on exposure to a common shock, on the trend of the unit, on the deviation of the outcome in the last year before the policy, or on growth before the policy. The fourth of these mechanisms corresponds to the decline before treatment documented by Ashenfelter (1978). A single unit is treated in approximately one fifth of the panels, as in comparative case studies, and up to half of the units are treated in the others. The simulated policies have no effect, because the model is required to learn only the error $\delta$, and equation (3) preserves any true effect.

### 3.3 Network and training

Each unit is represented by one token that contains its full history of residuals. The residuals are scaled by the standard deviation of the residuals of the untreated units, so that the estimates are invariant to the units of measurement. Each token also contains indicators for the observed years and for treatment status, the level of the unit before the policy relative to the other units, its last residual before the policy, the average of its observed residuals after the policy, and the numbers of units and treated units. The tokens are processed by a transformer encoder with six layers, eight attention heads and a width of 256, in which each unit attends to all other units. No positional encoding is used, so the ordering of the units does not affect the results. The averages of the treated and untreated tokens are concatenated and mapped to 19 quantiles of $\delta$, from the 5th to the 95th percentile. The network has approximately 3.4 million parameters and is initialised to reproduce the difference in differences estimate.

The network is trained by minimising the quantile loss of Koenker and Bassett (1978), averaged over the 19 quantile levels,

$$L = \frac{1}{19} \sum_{k=1}^{19} \max\{ \kappa_k(\delta - q_k), (\kappa_k - 1)(\delta - q_k) \}, \tag{4}$$

where $\kappa_k$ denotes the quantile level and $q_k$ the predicted quantile. The point estimate is based on the average of the 19 quantiles, and the 90 percent interval is bounded by the lowest and the highest. Each training step uses 256 newly simulated panels with 10 to 60 units, 3 to 12 years before the policy and 1 to 6 years after it. Training covered approximately 43 million simulated panels. A second model was trained under identical settings with a different random seed in order to assess the sensitivity of the results to the initialisation. After training, the model requires no further estimation or tuning, and an estimate for a new panel is obtained in a single forward pass.

## 4. Data and evaluation design

The evaluation uses 23 panels that are distributed with statistical software and are publicly available (Arel-Bundock, 2025). They cover employment, investment, wages, crime, health, public spending, patents, exchange rates and output, and the units range from workers and towns to countries. Table A2 describes the panels. Eleven of them were used during the development of the simulation design, including for an earlier forecasting model that was not pursued further, and therefore do not constitute an independent test. The remaining 12 panels were selected on the basis of topic and dimensions only, were not used in the development of the model, and were evaluated after the model had been finalised. These 12 panels, referred to as the held out panels, provide the main evidence, and results for all 23 panels are reported alongside them.

Because the true effect of an actual policy is rarely known, the evaluation follows Bertrand, Duflo and Mullainathan (2004) and assigns placebo policies whose true effect is zero. Each panel receives 90 placebo policies. For each policy, a window of years and between 10 and 60 units are drawn at random, and between one unit and one third of the units are treated. One third of the policies are assigned at random, one third are assigned mainly to units with a high or low average outcome before the policy, and one third are assigned mainly to units with high or low growth before the policy. The latter two groups are of particular interest because governments seldom adopt policies at random. Adoption often responds to high crime, weak growth or rising costs, and such responses can violate the assumption of parallel trends. An accurate estimator should report an effect close to zero in all of these cases.

PolicyPFN is compared with eight alternative estimators on identical placebo policies. Difference in differences compares average changes between treated and untreated units. The event study compares the change from the last year before the policy to the average of the subsequent years, which corresponds to the estimator of Callaway and Sant’Anna (2021) with one adoption date and no covariates. Synthetic control and synthetic difference in differences follow Abadie, Diamond and Hainmueller (2010) and Arkhangelsky et al. (2021). The average of these four estimates is included as a simple combination. Matrix completion follows Athey et al. (2021), with unit and year effects and a penalty selected by cross validation. MatrixFormer is applied with the weights released by Saha et al. (2026), both as released and after subtracting the average of each unit before the policy. The second version has a lower error on these panels.

Accuracy is measured by the root mean squared error of the estimated effects within each panel. The error is expressed relative to that of synthetic difference in differences and averaged geometrically across panels, so that each panel receives equal weight. Differences between estimators are assessed with the Wilcoxon signed rank test across panels and with 90 percent bootstrap intervals obtained by resampling panels. The intervals of difference in differences and the event study are clustered by unit, and those of synthetic difference in differences are based on 40 placebo assignments per policy. The analyses of matrix completion, MatrixFormer, larger panels, staggered adoption and actual policies were conducted after this evaluation without any change to the model.

# 5. Results

## 5.1 Accuracy

Table 1 presents the main results. PolicyPFN has the lowest error among the nine estimators, both on the hold out panels and on all panels. Relative to synthetic difference in differences, the error is lower by approximately one seventh, and the reduction is observed in each of the hold out panels. Relative to difference in differences, the error is lower by approximately two fifths. If the error consisted only of sampling variation, a reduction of this size would require almost three times as many independent observations. The average of difference in differences, the event study, synthetic control and synthetic difference in differences has an error that is about one quarter higher than that of PolicyPFN, which indicates that the improvement does not arise from combining several methods.

PolicyPFN also has a lower error than matrix completion and MatrixFormer. This result suggests that a general model for missing entries, even when pretrained, is less accurate for policy evaluation than a model trained specifically for this purpose. The finding applies to short panels, since Saha et al. (2026) evaluate MatrixFormer with at least 11 periods before the policy, whereas the windows considered here contain 3 to 12. Subtracting the average of each unit reduces the error of MatrixFormer substantially, but PolicyPFN remains more accurate on eleven of the twelve held out panels. Coglianese and Fang (2026) find that matrix completion performs best for three of their five outcomes, which is not the case here and supports their conclusion that the performance of a method depends on the context.

The event study has the second lowest error on the hold out panels. Its error is approximately one third lower than that of difference in differences, which agrees with the finding of Coglianese and Fang (2026) that normalising to the last period before the event improves precision. As Figure 1 shows, the event study is more accurate than PolicyPFN on five of the twelve held out panels, and the difference is largest for patents, where only five years of data are available. PolicyPFN nevertheless reduces the error by more than one tenth on average, and this reduction is statistically significant over all 23 panels. On the twelve held out panels, the bootstrap interval of the reduction also excludes zero, whereas the signed rank test does not reach statistical significance in this smaller sample.

The two estimators differ mainly in the consistency of their performance. The accuracy of the event study depends on how long shocks to the outcome last. When shocks fade quickly, as for murder rates, hours worked and jobless claims, the last year before the policy is an unreliable reference point, and the event study has a larger error than difference in differences. When shocks persist, as for prison populations and life expectancy, the last year is the better reference point, and the error of the event study is less than half that of difference in differences. PolicyPFN performs well in both situations, which suggests that the model infers from the panel how much weight the last year should receive. Its error exceeds that of synthetic difference in differences in only one of the 23 panels, and by 3 percent. This property is valuable in applied work, where the persistence of the outcome is difficult to establish from a short panel.

The results are not sensitive to the random initialisation. As Table A3 reports, a second model trained with a different random seed produces nearly identical errors and is more accurate than the event study and synthetic difference in differences on the same number of held out panels. Table A4 reports the errors for each panel. PolicyPFN has the lowest error in 12 of the 23 panels, and its average rank among the nine methods is 1.8, compared with 3.7 for both the event study and synthetic difference in differences. Consistent performance of this kind is important because Coglianese and Fang (2026) find that a method which performs well for one outcome can perform considerably worse for another.

**Table 1. Accuracy of PolicyPFN and eight alternative estimators**

| | Twelve held out panels | | | All 23 panels | | |
| --- | --- | --- | --- | --- | --- | --- |
| Method | Relative error | Difference in error (%) | Panels with lower error | Relative error | Difference in error (%) | Panels with lower error |
| PolicyPFN | 0.863 | | | 0.883 | | |
| Event study | 0.969 | −10.9<br>[−19.6, −2.1] | 7 of 12 | 1.012 | −12.7***<br>[−18.9, −6.6] | 16 of 23 |
| Synthetic DiD | 1.000 | −13.7***<br>[−17.7, −9.8] | 12 of 12 | 1.000 | −11.7***<br>[−14.6, −8.8] | 22 of 23 |
| MatrixFormer, units centred | 1.024 | −15.7***<br>[−20.1, −11.2] | 11 of 12 | 1.055 | −16.3***<br>[−19.6, −12.8] | 21 of 23 |
| Average of four methods | 1.087 | −20.6***<br>[−25.3, −15.9] | 12 of 12 | 1.118 | −21.0***<br>[−26.6, −15.3] | 19 of 23 |
| Matrix completion | 1.142 | −24.4***<br>[−29.2, −19.3] | 12 of 12 | 1.146 | −23.0***<br>[−27.2, −18.5] | 22 of 23 |
| MatrixFormer, as released | 1.212 | −28.8***<br>[−32.0, −25.4] | 12 of 12 | 1.190 | −25.8***<br>[−29.5, −21.7] | 21 of 23 |
| Difference in differences | 1.453 | −40.6***<br>[−48.4, −31.8] | 12 of 12 | 1.470 | −39.9***<br>[−46.4, −32.8] | 22 of 23 |
| Synthetic control | 2.208 | −60.9***<br>[−66.1, −54.9] | 12 of 12 | 2.358 | −62.6***<br>[−68.3, −55.9] | 23 of 23 |

Notes. Relative error is the root mean squared error divided by that of synthetic difference in differences (DiD), averaged geometrically over panels with 90 placebo policies each. The difference in error is that of PolicyPFN relative to the estimator in the row, with 90 percent bootstrap intervals in brackets. The last column of each block gives the number of panels in which the error of PolicyPFN is lower. ***, ** and * denote statistical significance at the 1, 5 and 10 percent levels in a Wilcoxon signed rank test over panels.

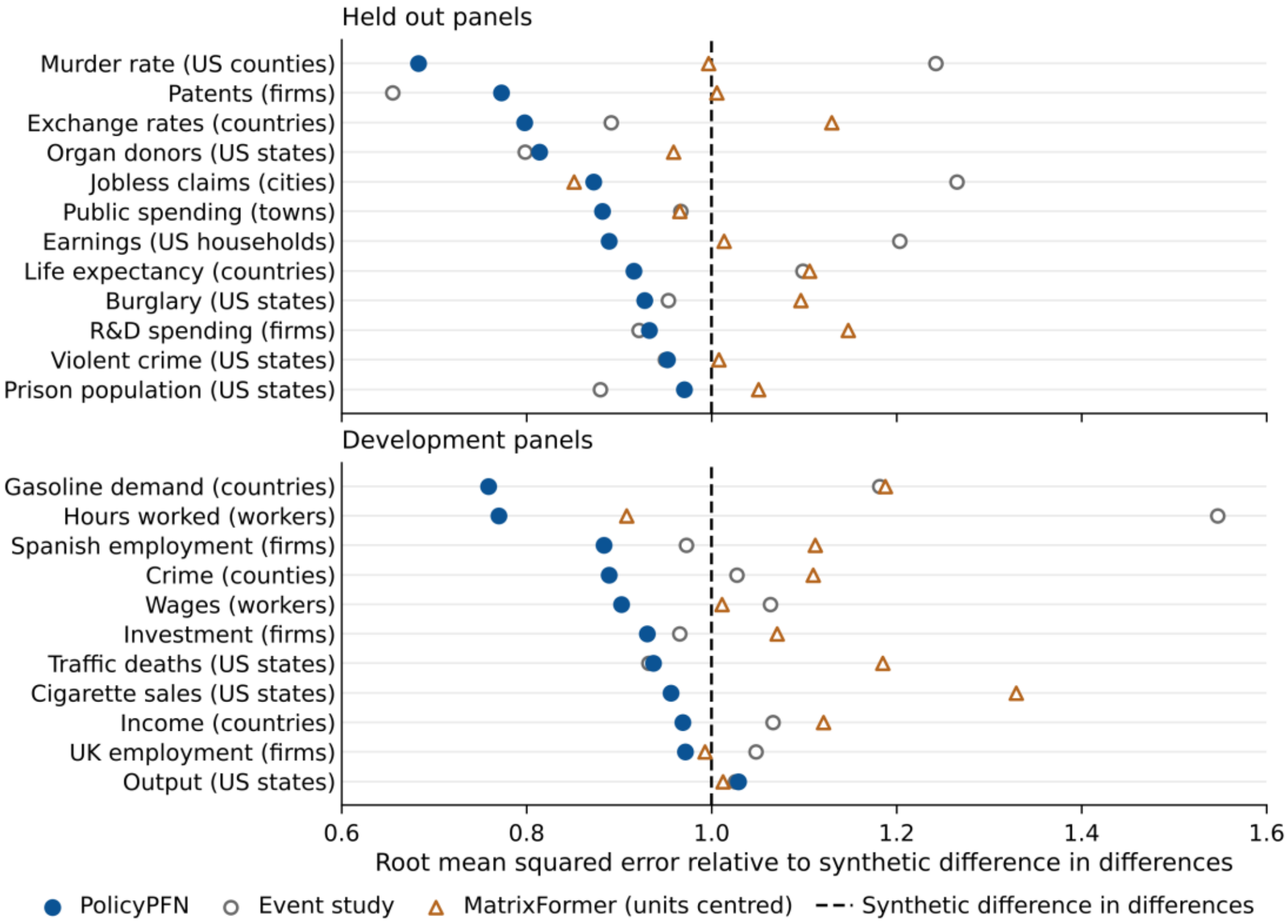

**Figure 1. PolicyPFN is more accurate than synthetic difference in differences in 22 of 23 panels.** Each row represents one panel with 90 placebo policies whose true effect is zero. The dashed line denotes the error of synthetic difference in differences, and values below one indicate higher accuracy. Panels are ordered by the error of PolicyPFN.

## 5.2 Selection into treatment

Table 2 reports the results by assignment mechanism. When treatment is random, most estimators have similar errors and the improvement from PolicyPFN is modest. The differences become larger when treatment is related to earlier growth. In this case the error of difference in differences more than doubles and its intervals cover the true effect in fewer than half of the cases. This result is in line with the selection problem described by Ashenfelter (1978), and Roth (2022) shows that conventional tests for differences in earlier trends often lack the power to detect such violations. Synthetic control has the largest error when treated units have extreme levels, because a weighted average of the remaining units cannot reproduce their outcomes. The error of PolicyPFN also increases when treatment is not random, but it remains the lowest under all three assignment mechanisms.

The validity of the intervals is as important as the accuracy of the point estimates, because policy conclusions often depend on whether an effect can be distinguished from zero. The intervals of difference in differences, the event study and synthetic difference in differences cover the true effect in less than 90 percent of cases even under random assignment, and their coverage declines further when treatment is related to earlier outcomes. This finding extends the concern of Bertrand, Duflo and Mullainathan (2004) from serial correlation to selection into treatment. The coverage of PolicyPFN remains close to the nominal level under all three assignment mechanisms. This higher coverage is not the result of wider intervals. On average, the intervals of PolicyPFN are 3 percent narrower than those of synthetic difference in differences, 4 percent narrower than those of the event study and 27 percent narrower than those of difference in differences. The uncertainty learned from simulated panels therefore transfers to real panels with only a small loss of coverage.

The improvement is larger when a longer history is available. As Table A5 shows, the error of PolicyPFN is approximately one fifth below that of synthetic difference in differences when more than six years are observed before the policy, and approximately one ninth below it when six years or fewer are observed. A longer history provides more information about the persistence of shocks, which determines whether the average of the earlier years or the last year is the more appropriate reference point. The relative error of difference in differences, by contrast, increases with the length of the history, because the estimator assigns equal weight to distant and recent years. Arkhangelsky et al. (2021) address this limitation by weighting periods, and the present results suggest that a weighting rule learned from simulated panels provides a further improvement.

**Table 2. Error and interval coverage by assignment mechanism, twelve held out panels**

| | Error (SD of yearly change) | | | Coverage of 90% intervals | | | | |
|---|---|---|---|---|---|---|---|---|
| Method | Random | Level | Growth | Random | Level | Growth | All | Interval width |
| PolicyPFN | 0.54 | 0.70 | 0.76 | 0.89 | 0.88 | 0.88 | 0.88 | 1.75 |
| Event study | 0.58 | 0.73 | 0.82 | 0.86 | 0.83 | 0.79 | 0.83 | 1.83 |
| Synthetic DiD | 0.60 | 0.80 | 0.91 | 0.88 | 0.82 | 0.74 | 0.81 | 1.81 |
| Average of four methods | 0.61 | 1.00 | 0.97 | | | | | |
| Difference in differences | 0.84 | 1.14 | 1.77 | 0.86 | 0.77 | 0.47 | 0.70 | 2.41 |
| Synthetic control | 0.78 | 3.02 | 1.37 | | | | | |

Notes. Errors and widths are in standard deviations of the yearly change of the outcome, averaged over panels. Policies are assigned at random, to units with extreme average levels before the policy, or to units with extreme growth before it. Intervals are not computed for synthetic control and the average of four methods.

## 5.3 Larger panels and staggered adoption

The model was trained on panels with at most 60 units, whereas many applications include several hundred. Table 3 reports the results when the same model is applied without modification to panels with 60 to 500 units. The improvement over synthetic difference in differences is maintained, and the improvement over the event study increases to almost one half. A possible explanation is that sampling variation declines with the number of units, so that the remaining error mainly reflects differences between treated and untreated units, which a larger sample does not eliminate. The main limitation concerns the intervals. With 500 units, coverage falls to approximately 81 percent, which indicates that the intervals are too narrow in very large panels.

**Table 3. Accuracy of PolicyPFN in larger panels**

| Units in the panel | 60 | 130 | 250 | 500 |
|---|---|---|---|---|
| Difference in error, event study (%) | −22.4***<br>[−29.9, −14.6] | −32.5***<br>[−41.1, −23.3] | −47.8**<br>[−59.7, −35.4] | −47.0*<br>[−62.0, −26.8] |
| Panels with lower error | 10 of 10 | 10 of 10 | 7 of 7 | 5 of 5 |
| Difference in error, synthetic DiD (%) | −20.4***<br>[−28.0, −13.5] | −20.0***<br>[−26.2, −12.7] | −22.5**<br>[−35.9, −10.0] | −28.7*<br>[−40.3, −16.7] |
| Panels with lower error | 10 of 10 | 8 of 10 | 7 of 7 | 5 of 5 |
| Coverage of 90% intervals | 0.86 | 0.88 | 0.85 | 0.81 |

Notes. The panels with at least 130 units are used, or those large enough for the column, with 36 placebo policies each. Definitions are as in Table 1.

Many policies are adopted at different dates across units. Following Callaway and Sant’Anna (2021), the model is applied to each adoption cohort separately, with units that remain untreated throughout the corresponding window as the comparison group, and the cohort estimates are then averaged. The evaluation includes a true effect that increases over time, a setting in which Goodman-Bacon (2021) shows that the regression with unit and year effects is biased. Table 4 is consistent with this result, as the error of the regression is almost twice that of PolicyPFN.

Difference in differences estimated by cohort is no more accurate than the regression, which indicates that an appropriate comparison group is not sufficient when adopters already differ from other units before adoption. The improvement over the event study is smaller but statistically significant. Coverage is approximately 86 percent when the errors of the cohorts are treated as independent and approximately 98 percent under a conservative combination that sums the weighted interval widths.

**Table 4. Accuracy under staggered adoption with an effect that increases over time**

| Method | Relative error | Difference in error (%) | Panels with lower error |
| --- | --- | --- | --- |
| PolicyPFN by cohort | 0.847 | | |
| Event study by cohort | 0.956 | −11.4*<br>[−18.8, −3.9] | 11 of 19 |
| Synthetic DiD by cohort | 1.000 | −15.3***<br>[−19.7, −10.8] | 17 of 19 |
| Two way fixed effects regression | 1.554 | −45.5***<br>[−53.7, −36.0] | 18 of 19 |
| Difference in differences by cohort | 1.676 | −49.5***<br>[−57.3, −40.3] | 18 of 19 |

Notes. Nineteen panels with at least seven years and 15 units, 36 designs each. Definitions are as in Table 1.

## 5.4 Applications to actual policies

Table 5 applies the model to four policies that have been studied extensively. For the tobacco control programme introduced in California in 1989, the model estimates that annual cigarette sales declined by 13 packs per person on average over the first six years, relative to an average of 111 packs before the programme. The interval excludes zero, and the estimate is larger in magnitude than the placebo estimates for 36 of the 38 comparison states. Abadie, Diamond and Hainmueller (2010) report an effect that increases over the following decade, which is compatible with a moderate average effect in the first six years. For German reunification, the model finds no statistically significant effect on income per person within six years, in line with Abadie, Diamond and Hainmueller (2015), who find that the loss emerges only after the initial years. Difference in differences yields a large positive estimate, but its error for the comparison countries is more than twice that of PolicyPFN.

For the onset of terrorism in the Basque Country around 1970, the estimated effect is negative, as in Abadie and Gardeazabal (2003), but it is not statistically significant with 16 comparison regions and six years of outcomes. For castle doctrine laws, which extended the legal use of force in self defence, the model estimates an increase in homicides of approximately 9 percent, close to the 8 percent reported by Cheng and Hoekstra (2013). The interval excludes zero when the errors of the adoption cohorts are treated as independent and includes zero under the conservative combination. The event study yields an estimate of only 2 percent for the same laws, which illustrates the sensitivity of conclusions to the choice of estimator. Because the true effects are unknown, these applications do not validate the model. They indicate that its estimates are broadly in line with previous studies.

**Table 5. Estimated effects of four actual policies**

| | California tobacco programme | German reunification | Basque terrorism | Castle doctrine laws |
| --- | --- | --- | --- | --- |
| Outcome | Packs per person | Income per person (US dollars) | Income per person (thousand US dollars) | Log homicide rate |
| PolicyPFN | −13.0*<br>(7.1) | −76<br>(673) | −0.100<br>(0.103) | 0.087* |
| 90 percent interval | [−20.1, −5.8] | [−557, 408] | [−0.259, 0.057] | [0.019, 0.156] |
| Event study | −11.2<br>(7.8) | 317<br>(761) | −0.070<br>(0.121) | 0.019 |
| Synthetic DiD | −11.2<br>(9.1) | 34<br>(666) | −0.164<br>(0.113) | 0.054 |
| Difference in differences | −15.8<br>(13.1) | 933<br>(1,619) | 0.033<br>(0.339) | 0.077 |
| Two way fixed effects | | | | 0.069 |
| Policy starts | 1989 | 1990 | 1970 | 2006 to 2010 |
| Years before and after | 12 and 6 | 12 and 6 | 12 and 6 | Up to 12 and 6 |
| Treated and comparison units | 1 and 38 | 1 and 16 | 1 and 16 | 21 and 29 |
| Placebo intervals that include zero | 34 of 38 | 13 of 16 | 13 of 16 | |

Notes. Root mean squared errors of placebo estimates for the comparison units are in parentheses. * marks PolicyPFN estimates whose 90 percent interval excludes zero, with the errors of the adoption cohorts treated as independent for castle doctrine laws. Under the conservative combination, that interval is [−0.027, 0.202].

## 6. Conclusion

This paper examines whether a transformer trained exclusively on simulated panels can improve the estimation of policy effects in real panels. On panels that were not used in its development, PolicyPFN has a lower average error than difference in differences, the event study, synthetic control, synthetic difference in differences, matrix completion and MatrixFormer. Its intervals cover the true effect in close to 90 percent of cases without being wider than those of the event study, synthetic difference in differences or difference in differences. The improvement is largest when adoption is related to earlier growth, which is the setting in which policy evaluation is most difficult. More generally, the results indicate that the model of the counterfactual outcome, which has traditionally been selected by the researcher, can be learned from simulated data and assessed on real panels.

The results have three implications for applied research. First, PolicyPFN can be reported alongside an event study normalised to the last year before the policy. Agreement between the two estimates indicates that the conclusion does not depend on the choice of estimator, whereas a difference between them indicates sensitivity to the reference period. Second, as Coglianese and Fang (2026) recommend, researchers can conduct placebo tests in their own setting by treating unexposed units as if they had adopted the policy. Such tests are inexpensive because the model requires no further training. Third, applying the same model to every evaluation reduces the risk that an estimator is selected on the basis of its results, which is relevant for governments and international organisations that evaluate many programmes.

PolicyPFN has limitations that also indicate directions for future research. It uses at most twelve years before the policy and six years after it, and it does not include covariates. Its intervals are too narrow in panels with several hundred units, which could be addressed by training on larger panels. As with any pretrained model, its accuracy depends on how well the simulated panels represent the data to which it is applied. Extending the simulations to longer periods, covariates and a wider range of outcomes would broaden the settings in which the model can be used.

### Data and code availability

All panels are public and are listed in Table A2. The data for the policies in Table 5 come from the public files of the synthdid and SyntheticControlMethods packages and from Rdatasets. The trained model, the training code and the code for every test are available at https://github.com/attaulmustafa47/policypfn.

### Use of generative AI

The author have used AI to fix the grammatical mistakes and later reviewed the manuscript in full. The author takes full responsibility for the content of the paper.

### Funding and competing interests

The author received no funding for this work and declares no competing interests

# Appendix

**Table A1. Settings of the simulator and of training**

| Component | Setting |
| --- | --- |
| Units and years | 10 to 60 units, 3 to 12 years before the policy, 1 to 6 after, uniform |
| Unit levels | Normal, spread multiplied by 10 to the power of a uniform draw between 0 and 1.5 |
| Common shocks | Up to three, each present with probability 0.5; autoregressive coefficient 0.995 or uniform between 0 and 1, with equal probability; normal loadings |
| Unit trends | Linear, normal slopes, present with probability 0.5 |
| Errors, lasting (60 percent) | Autoregressive coefficient $1 - 0.08u^2$ with $u$ uniform, plus small transitory noise |
| Errors, other (40 percent) | Autoregressive coefficient $1 - u^2$ with $u$ uniform, plus transitory noise of up to 1.2 standard deviations |
| Unequal volatility | Lognormal scale by unit, present with probability 0.5 |
| Convergence | High level units grow more slowly, present with probability 0.3 |
| Treated units | One unit with probability 0.2, otherwise uniform up to half of the units; at least four untreated |
| Assignment | Random with probability 0.35, otherwise related to level, shock exposure, trend, last year or growth with random weight and sign |
| Network | Six encoder layers, width 256, eight heads, feedforward width 512, GELU, no dropout; 3,376,659 parameters |
| Optimiser | AdamW, learning rate 0.0004, weight decay 0.0001, 500 warm up steps, cosine decay, gradient norm at most 1 |
| Length | 168,816 steps of 256 panels in five hours (second model 159,611 steps) |

Notes. New values are drawn for every panel. Both training runs use the same settings.

**Table A2. Panels used in the evaluation**

| Outcome | Units | Number | Years | Form | Source file |
|---|---|---|---|---|---|
| Life expectancy | Countries | 142 | 12 | Years | gapminder/gapminder |
| Prison population | US states | 51 | 14 | Log | wooldridge/prison |
| Violent crime | US states | 51 | 14 | Log | wooldridge/prison |
| Murder rate | US counties | 2,197 | 17 | Rate | wooldridge/countymurders |
| Public spending | Towns | 265 | 9 | As supplied | Ecdat/MunExp |
| R&D spending | Firms | 181 | 9 | As supplied | Ecdat/PatentsRD |
| Patents | Firms | 346 | 5 | Count | Ecdat/PatentsHGH |
| Burglary | US states | 50 | 11 | Log | causaldata/castle |
| Jobless claims | Cities | 22 | 9 | Log | wooldridge/ezunem |
| Earnings | US households | 595 | 7 | Log | AER/PSID7682 |
| Exchange rates | Countries | 17 | 104 quarters | Log | plm/Parity |
| Organ donors | US states | 27 | 6 quarters | Rate | causaldata/organ_donations |
| Investment | Firms | 10 | 20 | Log | plm/Grunfeld |
| UK employment | Firms | 138 | 6 | Log | plm/EmplUK |
| Spanish employment | Firms | 738 | 8 | Log | plm/Snmesp |
| Output | US states | 48 | 17 | Log | plm/Produc |
| Cigarette sales | US states | 46 | 30 | Log | plm/Cigar |
| Traffic deaths | US states | 48 | 7 | Log rate | AER/Fatalities |
| Gasoline demand | Countries | 18 | 19 | Log | plm/Gasoline |
| Income | Countries | 125 | 26 | Log | plm/SumHes |
| Crime | Counties | 90 | 7 | Log | plm/Crime |
| Hours worked | Workers | 532 | 10 | Log | plm/LaborSupply |
| Wages | Workers | 545 | 8 | Log | wooldridge/wagepan |

Notes. The first twelve panels are the held out panels. Source files are in the Rdatasets collection (Arel-Bundock, 2025). Units with missing years are excluded.

**Table A3. Results for a second model trained with a different random seed**

| | Twelve held out panels | | All 23 panels | |
|---|---|---|---|---|
| | Difference in error (%) | Panels with lower error | Difference in error (%) | Panels with lower error |
| Relative error of PolicyPFN, second model | 0.873 | | 0.885 | |
| Event study | −9.9<br>[−18.6, −1.0] | 7 of 12 | −12.6***<br>[−18.9, −6.3] | 16 of 23 |
| Synthetic DiD | −12.7***<br>[−17.0, −8.5] | 12 of 12 | −11.5***<br>[−14.5, −8.6] | 23 of 23 |
| MatrixFormer, units centred | −14.7***<br>[−19.3, −10.0] | 11 of 12 | −16.1***<br>[−19.4, −12.7] | 22 of 23 |
| Average of four methods | −19.7***<br>[−24.5, −14.9] | 12 of 12 | −20.8***<br>[−26.5, −15.0] | 19 of 23 |
| Matrix completion | −23.5***<br>[−28.3, −18.3] | 12 of 12 | −22.8***<br>[−27.1, −18.4] | 22 of 23 |
| MatrixFormer, as released | −27.9***<br>[−31.1, −24.6] | 12 of 12 | −25.6***<br>[−29.4, −21.6] | 21 of 23 |
| Difference in differences | −39.9***<br>[−47.7, −30.9] | 12 of 12 | −39.8***<br>[−46.2, −32.7] | 22 of 23 |
| Synthetic control | −60.4***<br>[−65.7, −54.4] | 12 of 12 | −62.5***<br>[−68.3, −55.8] | 23 of 23 |
| Coverage of 90% intervals | 0.89 | | 0.88 | |

Notes. The second model was trained on about 41 million simulated panels with unchanged settings. Definitions are as in Table 1.

## Table A4. Error by panel relative to synthetic difference in differences

| Panel | DiD | Event study | Synth. control | Average of four | Matrix compl. | Matrix-Former | Same, centred | Policy-PFN | Second run |
| --- | --- | --- | --- | --- | --- | --- | --- | --- | --- |
| Life expectancy (countries) | 2.65 | 1.10 | 2.17 | 1.32 | 1.55 | 1.52 | 1.11 | 0.92 | 0.93 |
| Prison population (US states) | 2.25 | 0.88 | 3.61 | 1.41 | 1.40 | 1.29 | 1.05 | 0.97 | 0.98 |
| Violent crime (US states) | 1.92 | 0.95 | 3.67 | 1.58 | 1.31 | 1.36 | 1.01 | 0.95 | 0.96 |
| Murder rate (US counties) | 0.80 | 1.24 | 1.27 | 0.78 | 0.82 | 1.08 | 1.00 | 0.68 | 0.68 |
| Public spending (towns) | 1.25 | 0.97 | 1.34 | 0.95 | 1.11 | 1.02 | 0.97 | 0.88 | 0.89 |
| R&D spending (firms) | 2.06 | 0.92 | 2.97 | 1.22 | 1.36 | 1.31 | 1.15 | 0.93 | 0.97 |
| Patents (firms) | 1.19 | 0.65 | 2.11 | 0.89 | 1.05 | 1.19 | 1.01 | 0.77 | 0.78 |
| Burglary (US states) | 1.68 | 0.95 | 1.85 | 1.15 | 1.25 | 1.22 | 1.10 | 0.93 | 0.94 |
| Jobless claims (cities) | 0.95 | 1.26 | 2.11 | 1.05 | 0.92 | 1.29 | 0.85 | 0.87 | 0.90 |
| Earnings (US households) | 1.15 | 1.20 | 1.96 | 0.95 | 0.97 | 1.19 | 1.01 | 0.89 | 0.90 |
| Exchange rates (countries) | 1.66 | 0.89 | 3.28 | 1.06 | 1.25 | 1.10 | 1.13 | 0.80 | 0.80 |
| Organ donors (US states) | 1.03 | 0.80 | 1.75 | 0.96 | 0.96 | 1.06 | 0.96 | 0.81 | 0.81 |
| Investment (firms) | 1.14 | 0.97 | 4.67 | 1.27 | 1.04 | 1.67 | 1.07 | 0.93 | 0.93 |
| UK employment (firms) | 1.57 | 1.05 | 2.55 | 1.21 | 1.22 | 1.10 | 0.99 | 0.97 | 0.96 |
| Spanish employment (firms) | 1.98 | 0.97 | 5.50 | 1.68 | 1.39 | 1.43 | 1.11 | 0.88 | 0.86 |
| Output (US states) | 2.21 | 1.03 | 6.04 | 1.91 | 1.37 | 1.54 | 1.01 | 1.03 | 1.00 |
| Cigarette sales (US states) | 1.86 | 0.96 | 3.21 | 1.12 | 1.31 | 1.16 | 1.33 | 0.96 | 0.97 |
| Traffic deaths (US states) | 1.37 | 0.93 | 1.49 | 0.92 | 1.11 | 1.16 | 1.18 | 0.94 | 0.95 |
| Gasoline demand (countries) | 2.29 | 1.18 | 4.21 | 1.32 | 1.33 | 1.09 | 1.19 | 0.76 | 0.77 |
| Income (countries) | 2.36 | 1.07 | 2.69 | 1.41 | 1.53 | 1.28 | 1.12 | 0.97 | 0.95 |
| Crime (counties) | 0.85 | 1.03 | 1.37 | 0.86 | 0.83 | 1.12 | 1.11 | 0.89 | 0.87 |
| Hours worked (workers) | 0.81 | 1.55 | 0.91 | 0.74 | 0.79 | 0.72 | 0.91 | 0.77 | 0.75 |
| Wages (workers) | 1.07 | 1.06 | 1.04 | 0.79 | 0.99 | 0.89 | 1.01 | 0.90 | 0.91 |

Notes. Values below one indicate higher accuracy than synthetic difference in differences. The first twelve panels are the held out panels.

## Table A5. Relative error by length of history, all 23 panels

| Method | More than six years before the policy | Six years or fewer |
| --- | --- | --- |
| PolicyPFN | 0.806 | 0.887 |
| Event study | 1.047 | 1.006 |
| Synthetic DiD | 1.000 | 1.000 |
| MatrixFormer, units centred | 0.968 | 1.043 |
| Average of four methods | 1.133 | 1.127 |
| Matrix completion | 1.244 | 1.109 |
| MatrixFormer, as released | 1.132 | 1.197 |
| Difference in differences | 1.741 | 1.372 |
| Synthetic control | 2.130 | 2.401 |

Notes. Root mean squared error relative to synthetic difference in differences on the same policies, averaged geometrically over panels.